\documentclass[
    aps,
    prl,
    reprint,
    superscriptaddress,
    amsmath,
    amssymb,
    floatfix,
]{revtex4-2}

\usepackage{graphicx}
\usepackage{dcolumn}
\usepackage{comment}
\usepackage{bm}
\usepackage{dsfont}
\usepackage{xcolor}
\usepackage{MnSymbol}
\definecolor{darkgreen}{RGB}{0,100,0}
\definecolor{darkblue}{RGB}{0, 51, 102}

\newcommand{\dt}{\Delta t}                            %
\newcommand{\order}[1]{\mathcal{O} (#1)}
\newcommand{\Din}{D_{\mathrm{in}}}
\newcommand{\Dout}{D_{\mathrm{out}}}

\newcommand{\D}[1]{\mathcal{D}#1}

\newcommand{\Id}{\mathds{1}}
\newcommand{\av}[1]{\left\langle #1 \right\rangle}

\newcounter{emapp}
\renewcommand{\theemapp}{\Alph{emapp}}
\newcommand{\emappendix}[2]{\refstepcounter{emapp}\label{#1}\setcounter{equation}{0}\renewcommand{\theequation}{\theemapp\arabic{equation}}\renewcommand{\theHequation}{\theemapp.\arabic{equation}}\textit{Appendix~\theemapp: #2}---}

\usepackage[hidelinks]{hyperref}

\begin{document}

\global\long\def\N{\mathrm{\mathcal{N}}}%
\global\long\def\Z{\mathcal{Z}}%
\global\long\def\W{\mathcal{W}}%
\global\long\def\P{\mathcal{P}}%
\global\long\def\tV{\tilde{V}}%
\global\long\def\T{\mathrm{T}}%
\global\long\def\at#1#2{\left.#1\right|_{#2}}%
\global\long\def\tr{\mathrm{tr}}%
\global\long\def\b{\boldsymbol{}}%

\title{How learning shapes connectivity in low-rank recurrent neural networks}

\author{Lars Schutzeichel}
\email{l.schutzeichel@fz-juelich.de}
\affiliation{Institute of Biological Information Processing (IBI-3),  J\"ulich Research Centre, Germany}
\affiliation{Institute for Advanced Simulation (IAS-6), J\"ulich Research Centre, Germany}
\affiliation{RWTH Aachen University, Germany}

\author{David Dahmen}
\affiliation{Institute for Advanced Simulation (IAS-6), J\"ulich Research Centre, Germany}

\author{David G. Clark}
\thanks{These authors contributed equally and are listed in alphabetical order.}
\affiliation{Center for Computational Neuroscience, Flatiron Institute, Simons Foundation, New York, USA}

\author{Moritz Helias}
\thanks{These authors contributed equally and are listed in alphabetical order.}
\affiliation{Institute for Advanced Simulation (IAS-6), J\"ulich Research Centre, Germany}
\affiliation{Department of Physics, Faculty 1, RWTH Aachen University, Germany}

\author{Francesca Mastrogiuseppe}
\thanks{These authors contributed equally and are listed in alphabetical order.}
\affiliation{International School of Advanced Studies (SISSA), Trieste, Italy}

\begin{abstract}
As biological and artificial networks learn tasks, their connectivity and activity acquire structure. What does this structure look like?
We develop a Bayesian theory of learning in low-rank recurrent networks, whose dynamics are described by a few collective variables.
For large networks, we derive the distribution of learned connectivity weights in closed form, self-consistently with these dynamics. As task pressure grows, the connectivity distribution develops correlations at a first-order transition, then becomes non-Gaussian, forming subpopulations of functionally specialized units shaped by the activation function.

\end{abstract}

\maketitle

Recurrent networks with random connectivity have long provided a framework to study collective dynamics in high-dimensional neural, ecological, and machine learning systems \citep{sompolinsky1988chaos, altieri2021properties, roy2020complex, poole2016exponential, krishnamurthy2022theory, clark2023dimension}.
As such systems adapt to their environment or learn to perform tasks, however, their connectivity and activity acquire structure. This structure emerges via a loop: while connectivity shapes collective dynamics and network function, function itself influences connectivity through learning. Connectivity and collective dynamics must therefore be determined jointly.

Recent work suggests that task-adapted connectivity often takes a low-dimensional form, organizing networks along a few functionally relevant dimensions \citep{sussillo2009generating, gallego2017neural, thibeault2024lowrank, schuessler2020interplay, martin2021implicit, hu2022lora}.
Low-rank recurrent neural networks (lrRNNs) are an increasingly prominent class of models in which the connectivity is explicitly constrained to have low rank \citep{mastrogiuseppe2018linking, dubreuil2022role, clark2025connectivity}.
This yields dynamics that can be described in terms of a few collective variables, often called latent variables \citep{eliasmith2003neural, mastrogiuseppe2018linking, podlaski2024approximating, schmutz2025emergent}.
In neuroscience, low-rank connectivity is widely used for modeling behavioral tasks \citep{mastrogiuseppe2018linking, dubreuil2022role, beiran2023parametric} and recorded brain activity \citep{valente2022extracting, pals2024inferring}.
It is also common in artificial neural networks \citep{funahashi1993approximation, sussillo2009generating, hu2022lora}, where it emerges naturally in a range of optimization settings \citep{schuessler2020interplay, martin2021implicit}.

How does learning shape the connectivity and activity of lrRNNs?
Most studies have explored this question numerically \citep{dubreuil2022role, beiran2023parametric}. Analytical studies have focused on specific tasks \citep{rivkind2017local, mastrogiuseppe2019geometrical, barakromani2021mapping, hruza2026} or on linear networks, whose computational capabilities are severely limited \citep{GerBarak2025learning, schuessler2020interplay, schuessler2024aligned, susman2021quality}. %
As a result, a general theoretical account of how tasks shape lrRNNs remains lacking.
Here, we address this gap by combining dynamical mean-field theory for recurrent networks \citep{sompolinsky1988chaos, aljadeff2015transition, kadmon2015transition, mastrogiuseppe2018linking, beiran2021shaping, schuessler2020dynamics, clark2025connectivity}
with a Bayesian formalism for task learning \citep{li2021statistical, fischer24, rubin2024unified, lauditi2025adaptive, clark2026structure, bauer2026unified}.
For arbitrary tasks, our theory predicts the structure of learned connectivity and latent dynamics, and how it shapes task performance.

For a network of $N$ units, a rank-$R$ connectivity matrix can be written as
\begin{equation}
    J_{ij}=\frac{1}{N}\sum_{r=1}^R m_{ri}n_{rj},
    \label{eq:J_def}
\end{equation}
where we refer to $m_{ri}$ and $n_{rj}$ as recurrent weights.
In classical mean-field theories of task-naive lrRNNs \citep{mastrogiuseppe2018linking, schuessler2020dynamics, beiran2021shaping, clark2025structure}, the weights associated with each unit $i$ are drawn independently from a prescribed distribution.
Our theory shows that task-adapted networks retain this important property: in the large-network limit, the joint weight distribution factorizes across units.
This factorization is non-trivial, because learning in finite networks generally induces correlations between different units through their shared contribution to the readout.
Classical mean-field descriptions therefore remain applicable, with task-adapted single-unit weight distributions that we determine self-consistently with the dynamics.

Previous work has shown that simple weight distributions, such as multivariate Gaussians, restrict lrRNNs to a limited range of dynamics \citep{mastrogiuseppe2018linking}, whereas sufficiently complex distributions enable them to approximate arbitrary dynamics \citep{beiran2021shaping, funahashi1993approximation}.
Our theory reveals which connectivity distributions arise from the task demands themselves.
We show that their complexity is tuned by a parameter we call adaptation strength \citep{lauditi2025adaptive, clark2026structure, schuessler2024aligned}, which controls the pressure to satisfy the task and thus the degree to which the network adapts to it.
Increasing the adaptation strength first induces correlations via a first-order phase transition, then leads to strongly non-Gaussian, multimodal weight distributions.
In line with previous work \citep{dubreuil2022role}, this structure reflects the emergence of functionally specialized subpopulations with distinct temporal responses.
Crucially, these subpopulations emerge only in nonlinear networks, and their structural and functional properties depend strongly on the activation function.

\begin{figure}[t]
    \centering
    \includegraphics[width=\linewidth]{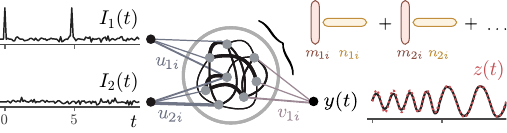}
    \caption{\small\textbf{Setup.} A low-rank recurrent neural network is trained to match its readout $y(t)$ to the target $z(t)$. The inputs $I_1(t)$ and $I_2(t)$ enter through weights $u_{1i}$ and $u_{2i}$, and $v_{1i}$ are the readout weights. The recurrent connectivity is built from the weights $m_{ri}$ and $n_{ri}$.
    In the cycling task shown here, a pulse on either input channel starts a fast, small-amplitude oscillation in the target. A second pulse on the same channel switches the target to a slow, large-amplitude oscillation.
    }
    \label{fig:model_sketch}
\end{figure}

\textit{Model}---We study lrRNNs of $N$ units, with $\Din$ input and $\Dout$ output channels (Fig.~\ref{fig:model_sketch}). The activation $x_i(t)$ of unit $i=1, \ldots, N$ obeys
\begin{equation}
\frac{d x_{i}(t)}{d t}= -x_{i}(t)\,+\,\sum_{j=1}^N J_{ij} \phi(x_j(t)) \,+\,\sum_{d=1}^{\Din}u_{di}\,I_{d}(t),
\label{eq:def_dynamics}
\end{equation}
where $\phi(x)$ is the activation function, $I_d(t)$ are input sources, and $u_{di}$ are input weights. We take the connectivity matrix $J_{ij}$ to be rank-$R$, given by Eq.~\eqref{eq:J_def}. The readouts, with readout weights $v_{dj}$, are
\begin{equation}
y_{d}(t)=\frac{1}{\gamma N}\sum_{j=1}^{N}v_{dj}\,\phi(x_{j}(t)),
\label{eq:def_readout}
\end{equation}
where $d=1,\dots,\Dout$.
The readout is scaled by $1/N$, known as $\mu$P scaling \citep{GregYang2021,RubinFischer25a,mastrogiuseppe2018linking, schuessler2020interplay}, and by $1/\gamma$, where $\gamma>0$ is the adaptation strength \citep{lauditi2025adaptive}.

The dynamics can be studied through latent variables, which are magnetization-like order parameters defined as
\begin{equation}
\kappa_{r}(t)=\frac{1}{N}\sum_{j=1}^{N}\,n_{rj}\,\phi(x_{j}(t)),
\label{eq:def_kappa}
\end{equation}
with $r=1,\dots,R$.
For the initial condition $x_i(0)=0$, the solution of Eq.~\eqref{eq:def_dynamics} can be written
\begin{align}
x_{i}(t)={}&\sum_{r=1}^{R}\,m_{ri}\,\tilde{\kappa}_{r}(t)\,+\,\sum_{d=1}^{\Din}u_{di}\,\tilde{I}_{d}(t), \label{eq:def_xfunctional}
\end{align}
with the low-pass filtered variables $\tilde{\kappa}_r(t)=(E*\kappa_r)(t)$
and $\tilde{I}_d(t)=(E*I_d)(t)$, and exponential kernel $E(t)=e^{-t}\Theta(t)$, where $\Theta(t)$ is the Heaviside step function.

For notational convenience, we use bold symbols for vectors whose dimensions are given by the rank, the input or output dimensionality, or combinations thereof. The weights of unit $i$ are thus represented by $\bm{m}_i, \bm{n}_i \in \mathbb{R}^{R}$,
$\bm{u}_i \in \mathbb{R}^{\Din}$,
$\bm{v}_i \in \mathbb{R}^{\Dout}$, collected into
$\bm{w}_i = (\bm{u}_i, \bm{m}_i, \bm{n}_i, \bm{v}_i)
\in \mathbb{R}^{\Din + 2R + \Dout}$.
When the weights $\bm{w}_i$ are sampled independently across units from a distribution $p(\bm{w})$, as in previous studies, the law of large numbers allows replacing the average over units in Eq.~\eqref{eq:def_kappa} in the large-network limit with an expectation over connectivity, yielding the self-consistent mean-field equation \citep{mastrogiuseppe2018linking, beiran2021shaping, dubreuil2022role}
\begin{equation}
\bm{\kappa}(t)=\av{\bm{n}\,\phi\left( \bm{m}^{\top}\tilde{\bm{\kappa}}(t)\,+\,\bm{u}^\top\,\tilde{\bm{I}}(t)\right)}_{p(\bm{w})}.
\label{eq:prior_kappa}
\end{equation}

\begin{figure*}[t]
    \centering
    \includegraphics[width=\textwidth]{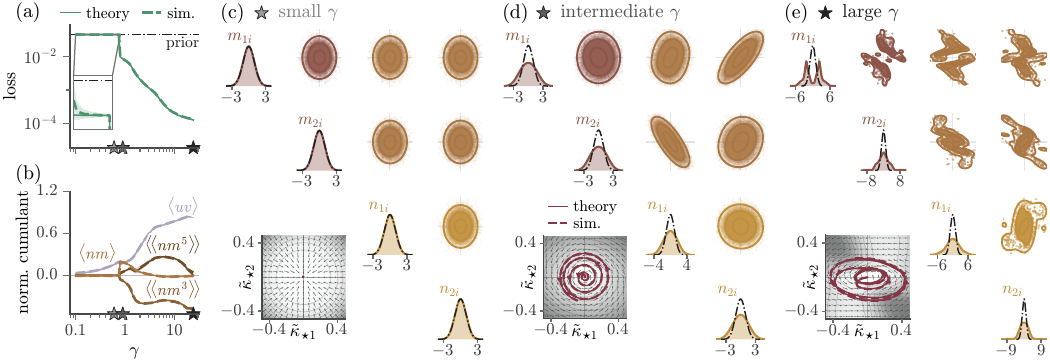}
    \caption{\small\textbf{Emergence of non-Gaussian connectivity structure.} All panels show a rank-two network trained on the cycling task (Fig.~\ref{fig:model_sketch}), with $N=1000$ units in simulations. In the connectivity panels, solid lines show theory, dots and filled histograms show simulations, and dash-dotted lines show the prior.
    Shaded bands represent standard deviation across network samples.
    (a) Task loss. The inset shows a magnified view at small $\gamma$, with linear vertical scale. Solid lines: theory; dashed lines: simulations.
    (b) Cumulants of the recurrent, input, and readout weights.
    For the recurrent weights, cumulants are computed by projecting $\bm{n}$ and $\bm{m}$ onto a common unit-norm vector and then averaging over such vectors.
    We normalize cumulants by the product of the standard deviations of the variables involved.
    (c)--(e) Example networks at $\gamma=0.6$, $0.9$, and $24.1$, marked by stars in (a) and (b). Diagonal panels show marginal distributions of the recurrent weights, and off-diagonal panels show their joint distributions. Bottom-left insets show the flow field of the latent dynamics $\tilde{\bm{\kappa}}(t)$, with the trajectory from one trial in dark red. Darker gray indicates higher speed.
    }
    \label{fig:gamma}
\end{figure*}

\textit{Bayesian theory of learning}---During task learning, connectivity adapts so that the readout $\bm{y}(t)$ matches a target $\bm{z}(t)$ on an interval $t \in [0, T]$.
To describe this process, we develop a theory based on a Bayesian formalism, in which training corresponds to conditioning the connectivity distribution on the task inputs and the readout targets \citep{sompolinsky1990learning, Krogh_Hertz_1992,Seung_Sompo_1992}.
Starting from a prior that is independent across units, $p(\{\bm{w}_i\}_i)=\prod_{i=1}^{N}p(\bm{w}_i)$, and that, for simplicity, we take as a standard Gaussian, $p(\bm{w}_i)=\mathcal{N}(\bm{0},\Id)$, the ensemble of task-adapted networks is described by the posterior $p(\{\bm{w}_i\}_i|\bm{z},\bm{I})\propto p(\bm{z}|\{\bm{w}_i\}_i,\bm{I})\,p(\{\bm{w}_i\}_i)$. We omit the time argument when referring to an entire time trajectory, e.g., $\bm{z}=\{\bm{z}(t)\}_{t\in[0,T]}$.
To characterize this ensemble, we define the partition function
\begin{align}
    Z = \int d\{\bm{w}_i\}_i\,e^{-\frac{N \gamma^2}{\sigma^2}\mathcal{L}(\bm{z}|\{\bm{w}_i\}_i,\bm{I})}\,p(\{\bm{w}_i\}_i),
    \label{eq:partition_function}
\end{align}
where the exponential factor, corresponding to the likelihood $p(\bm{z}|\{\bm{w}_i\}_i,\bm{I})$, is written in terms of the loss
\begin{equation}
\mathcal{L}(\bm{z}|\{\bm{w}_i\}_i,\bm{I})=\frac{1}{2}\int_{0}^{T}\frac{dt}{T\,\Dout}\,\sum_{d=1}^{\Dout}(y_{d}(t) - z_{d}(t))^{2}.
\label{eq:def_loss}
\end{equation}
The temperature-like parameter $\sigma^2$ sets how strongly readout errors are penalized; at finite $\sigma$, the readout does not match the target exactly. The factor $\gamma^2$ compensates the factor $1/\gamma$ in the readout, Eq.~\eqref{eq:def_readout}. We make the roles of $\sigma$ and $\gamma$ precise below.
Although abstract, this formalism admits a concrete interpretation: the posterior coincides with the stationary distribution of the weights under noisy gradient descent with weight decay, with the noise strength set by $\sigma^2$ \citep{Seung_Sompo_1992,fischer24,lauditi2025adaptive,clark2026structure,bauer2026unified}.

To compute the partition function, Eq.~\eqref{eq:partition_function}, we enforce the definitions of the latent variables and the readouts, Eqs.~\eqref{eq:def_readout} and \eqref{eq:def_kappa}, using Dirac distributions through the conjugate fields $\hat{\bm{\kappa}}$ and $\hat{\bm{y}}$, yielding
\begin{align}
Z={}&\int\mathcal{D}\bm{y}\,\int\mathcal{D}\hat{\bm{y}}\int\mathcal{D}\bm{\kappa}\int\mathcal{D}\hat{\bm{\kappa}}\,
e^{-N\mathcal{S}(\bm{z},\bm{y},\hat{\bm{y}},\bm{\kappa},\hat{\bm{\kappa}}|{\bm{I}})},
\label{eq:bayes_action}
\end{align}
with the action $\mathcal{S}=(\gamma^{2}/\sigma^2)\mathcal{L}(\bm{z}|\bm{y})+\mathcal{S}_{0}(\bm{y},\hat{\bm{y}},\bm{\kappa},\hat{\bm{\kappa}}|{\bm{I}})$. The term $\mathcal{S}_0$ does not depend on the readout target $\bm{z}$; it corresponds to the action of a task-naive network with connectivity drawn from the prior.
The loss $\mathcal{L}$ depends on the activations of all units through the readout $\bm{y}$, and therefore on their weights [Eqs.~\eqref{eq:def_dynamics} and \eqref{eq:def_readout}].
Consequently, learning generally induces statistical dependencies between the weights of different units.

Because of the factor $N$ in the exponent, in the large-network limit $N\to\infty$, the integrals in Eq.~\eqref{eq:bayes_action} are dominated by the saddle point of the action, with the corresponding saddle-point values denoted hereafter by the subscript $\star$. %
The latent variables and readouts, along with their conjugate fields, therefore concentrate at their saddle-point values across network realizations~\citep{touchette2009large, vanmeegen2021large}.
Remarkably, this concentration eliminates the dependencies between different units' weights, because units interact only through the latent variables, readouts, and their conjugate fields.
In particular, the weights $\bm{w}_i$ of different units thus become independent and identically distributed according to the single-unit posterior
\begin{align}
p(\bm{w}|&\bm{z},\bm{I})\propto \, p(\bm{w})\notag\\
&\times \, e^{\int_{0}^{T} dt\,(\bm{n}^\top\hat{\bm{\kappa}}_{\star}(t)\,+\,\bm{v}^\top\hat{\bm{y}}_{\star}(t)/\gamma)\,\phi(\bm{m}^{\top}\tilde{\bm{\kappa}}_{\star}(t)\,+\,\bm{u}^\top\,\tilde{\bm{I}}(t))},
\label{eq:tilted_weights}
\end{align}
where we drop the unit index $i$.

The fields $\tilde{\bm{\kappa}}_{\star}(t)$, $\hat{\bm{\kappa}}_{\star}(t)$, and $\hat{\bm{y}}_{\star}(t)$ in Eq.~\eqref{eq:tilted_weights} are given by averages over this posterior, so that the connectivity distribution and the latent dynamics are determined jointly and self-consistently (saddle-point equations in Appendix~\ref{app:saddle}). In particular, $\bm{\kappa}_{\star}(t)$ obeys the classical mean-field equation, Eq.~\eqref{eq:prior_kappa}, with the prior $p(\bm{w})$ replaced by the posterior $p(\bm{w}|\bm{z},\bm{I})$. The conjugate field $\hat{\bm{y}}_{\star}(t) = \gamma^2(\bm{z}(t) - \bm{y}_{\star}(t))/(\sigma^{2}\Dout T)$
measures the readout error, as it also occurs in feedforward networks \citep{rubin2024unified,RubinFischer25a}, while $\hat{\bm{\kappa}}_{\star}(t)$ describes backward-propagated errors through the recurrent dynamics.

The readout $\bm{y}_{\star}(t)$ takes the form of a kernel ridge-regression prediction of the target, with a kernel determined by the saddle-point activity and regularization controlled by $\sigma^2$ (derivation in Appendix~\ref{app:saddle}).
The parameter $\sigma$ therefore controls the accuracy of the target reconstruction for a given kernel.
The parameter $\gamma$ plays a different role. By governing how the input and recurrent weights adapt, it contributes to shaping the activity and the resulting kernel.
In the limit $\sigma\to\infty$, in which the loss term drops out of the action ($\mathcal{S}\to\mathcal{S}_0$), networks are sampled from the prior. Both conjugate fields vanish, and the saddle-point solution recovers the classical mean-field equation, Eq.~\eqref{eq:prior_kappa}.
In the limit $\gamma\to0$, both conjugate fields again vanish, and the input and recurrent weights remain distributed according to the prior. Unlike for $\sigma\to\infty$, however, the readout is fitted to the target, through a kernel computed from task-naive activity \citep{chizat2019lazy, lauditi2025adaptive, clark2026structure}. Because this limit is taken after $N\to\infty$, the readout of a finite network concentrates on this limit only for $N\gamma^2\gg1$ (derivation in Appendix~\ref{app:saddle}).

\textit{Non-Gaussian connectivity}---For a linear activation function, the exponent in Eq.~\eqref{eq:tilted_weights} is quadratic in the weights, so the single-unit posterior remains Gaussian.
For a nonlinear activation function, this exponent is linear in $\bm{n}$ and $\bm{v}$ but nonlinear in $\bm{u}$ and $\bm{m}$, so the posterior is in general non-Gaussian.

\begin{figure*}
    \centering
    \includegraphics[width=\textwidth]{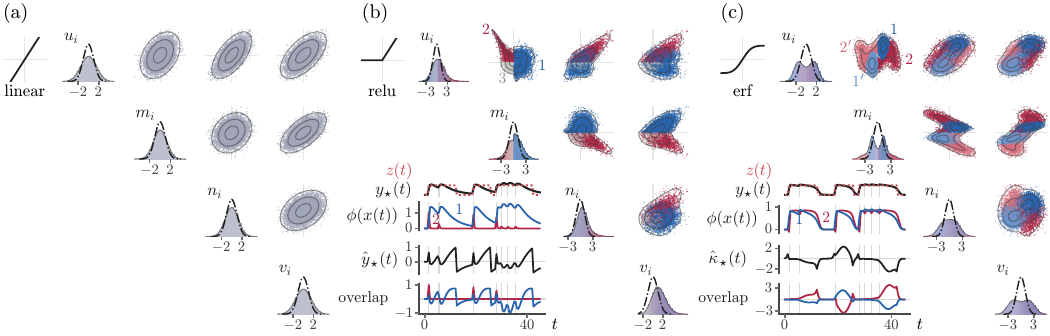}
    \caption{\small\textbf{Emergence of functional specialization.} Rank-one networks trained on a boxcar task, for
    $\gamma=1.5$, with $N=1000$ in simulations. Networks in (a)--(c) use different activation functions (top-left insets).
    Each panel shows the distributions of input, recurrent, and readout weights (as in Fig.~\ref{fig:gamma}, solid lines are theory and dots/histograms are simulations).
    In (b) and (c), we use $\|\bm{\Delta}(\bm{u},\bm{m})\|^2$ [Eq.~\eqref{eq:posterior_um}] to identify functional subpopulations (details in Appendix~\ref{app:clustering}).
    The bottom-left inset shows, from top to bottom:
    the readout and target; the mean activity of units in subpopulations 1 and 2; one of the two conjugate fields, encoding the most representative task-error signal; the overlap between activity and this field in subpopulations 1 and 2.
    The last quantity, defined in Appendix~\ref{app:clustering}, quantifies the time-resolved contribution of each subpopulation to $\|\bm{\Delta}(\bm{u},\bm{m})\|^2$.
    In (b), light gray indicates a subpopulation with negligible activity, not shaped by learning.
    In (c), the symmetry of the activation function gives rise to pairs of symmetric subpopulations ($1$ and $1'$, $2$ and $2'$); only the activity of subpopulations $1$ and $2$ is shown (the other two have symmetric activity profiles).
}
    \label{fig:act}
\end{figure*}

In Fig.~\ref{fig:gamma}, we illustrate the posterior for a rank-two network trained on a cycling task \citep{russo2018motor}, in which the readout must switch from a fast, small-amplitude oscillation to a slow, large-amplitude oscillation in response to input pulses (Fig.~\ref{fig:model_sketch}).
As the adaptation strength $\gamma$ increases, learning passes through three regimes, and across this range, the theory agrees closely with simulations [Figs.~\ref{fig:gamma}(a) and~\ref{fig:gamma}(b)].
At small $\gamma$ [Fig.~\ref{fig:gamma}(c)], the distribution of the recurrent weights $\bm{m}$ and $\bm{n}$ remains close to the uncorrelated Gaussian prior. Therefore, the latent dynamics, described by two latent variables, remain unchanged by learning [Fig.~\ref{fig:gamma}(c), bottom left].
Only the readout weights adapt, developing correlations with the input weights [Fig.~\ref{fig:gamma}(b), gray], and the loss decreases marginally relative to the prior [Fig.~\ref{fig:gamma}(a), inset].
At intermediate $\gamma$ [Fig.~\ref{fig:gamma}(d)], above a critical adaptation strength, the recurrent weights abruptly begin to adapt. Their distribution develops correlations [Fig.~\ref{fig:gamma}(b)], but remains close to Gaussian.
These correlations reconfigure the latent dynamics \citep{mastrogiuseppe2018linking}, giving rise to a ring-shaped rotational flow [Fig.~\ref{fig:gamma}(d), bottom left]. The frequency of this flow matches that of the slow target oscillation, enabling the network to reproduce the slow oscillation accurately, but not the fast one, and leading to a discontinuous drop in the loss [Fig.~\ref{fig:gamma}(a)]. This drop marks a first-order transition, at which the minimum of the action, and with it the posterior distribution, jumps abruptly from one saddle point to another.
At large $\gamma$ [Fig.~\ref{fig:gamma}(e)], the connectivity distribution deviates strongly from Gaussian and becomes multimodal. Correlations between recurrent weights decrease, but higher-order cumulants become large [Fig.~\ref{fig:gamma}(b)]. In our example, multimodality is most apparent in the distribution of $m_{1}$ [Fig.~\ref{fig:gamma}(e)]. This connectivity structure allows a richer reconfiguration of the latent dynamics. The latent trajectory now traces an inner circle, corresponding to the fast, small-amplitude oscillation, before switching to a separate outer circle, corresponding to the slow, large-amplitude oscillation [Fig.~\ref{fig:gamma}(e), bottom left].
Correspondingly, the loss becomes small [Fig.~\ref{fig:gamma}(a)].
The same three regimes appear in a flip-flop task, in which the readout must hold the sign of the most recent input pulse (Appendix~\ref{app:flipflop}, Fig.~\ref{fig:appendix_flipflop}).

\textit{Functional specialization}---In lrRNNs, non-Gaussian connectivity distributions can be interpreted as reflecting subpopulations of units with distinct connectivity profiles \citep{dubreuil2022role}. We now show that these subpopulations are also functionally specialized, responding selectively during different task epochs.

The distribution of activations is governed by the joint distribution of $\bm{u}$ and $\bm{m}$ [Eq.~\eqref{eq:def_xfunctional}]. To obtain this distribution we observe that, conditioned on $\bm{u}$ and $\bm{m}$, the weights $\bm{n}$ and $\bm{v}$ are jointly Gaussian, with the prior covariance and with conditional mean given by $\bm{\Delta}(\bm{u},\bm{m})=\int_{0}^{T}dt\,\bm{\delta}(\bm{u},\bm{m},t) \in \mathbb{R}^{R+\Dout}$, where we have defined
\begin{align}
\bm{\delta}(\bm{u},\bm{m},t)=\phi\big(\bm{m}^{\top}\tilde{\bm{\kappa}}_{\star}(t)+\bm{u}^{\top}\tilde{\bm{I}}(t)\big)\begin{pmatrix}\hat{\bm{\kappa}}_{\star}(t)\\ \hat{\bm{y}}_{\star}(t)/\gamma\end{pmatrix}.\label{eq:delta}
\end{align}
Integrating out $\bm{n}$ and $\bm{v}$ from Eq.~\eqref{eq:tilted_weights}, we obtain
\begin{align}\label{eq:posterior_um}
p(\bm{u},\bm{m}|\bm{z},\bm{I})\propto p(\bm{u},\bm{m})\,e^{\frac{1}{2} \|{\bm{\Delta}(\bm{u},\bm{m})} \|^2}.
\end{align}
Thus, learning favors weights where $\|\bm{\Delta}(\bm{u},\bm{m})\|^2$ is large.

Inspection of Eq.~\eqref{eq:delta} suggests two ways in which this can occur. First, the weights $\bm{u}$ and $\bm{m}$ can generate large-amplitude activity, which favors high-activity subpopulations.
Second, the weights $\bm{u}$ and $\bm{m}$ can generate activity that is correlated over time with the conjugate fields $\hat{\bm{\kappa}}_{\star}(t)$ and $\hat{\bm{y}}_{\star}(t)$. Because these fields measure task errors, subpopulations of this second kind are expected to be active selectively during computationally demanding task epochs, when errors are largest.

In Fig.~\ref{fig:act}, we test these predictions in rank-one networks trained on a boxcar task, in which the readout must remain high for a fixed duration after each input pulse. We compare three networks with different activation functions: linear [Fig.~\ref{fig:act}(a)], threshold-linear [Fig.~\ref{fig:act}(b)], and sigmoidal [Fig.~\ref{fig:act}(c)].
As expected from Eq.~\eqref{eq:tilted_weights}, the linear network develops only Gaussian connectivity distributions [Fig.~\ref{fig:act}(a)]. We thus analyze the subpopulation structure of the other two networks [Figs.~\ref{fig:act}(b) and~\ref{fig:act}(c)], starting from the joint distribution of $\bm{u}$ and $\bm{m}$, Eq.~\eqref{eq:posterior_um}.
Units are clustered into subpopulations according to their contribution to $\|\bm{\Delta}(\bm{u},\bm{m})\|^2$ (details in Appendix~\ref{app:clustering}). Standard clustering of the weights \citep{dubreuil2022role} yields similar results (Supplemental Material).

In the threshold-linear network [Fig.~\ref{fig:act}(b)], learning produces two specialized subpopulations (1, blue; 2, red), together with a third subpopulation of vanishing activity (3, gray) that remains unaffected by learning.
The first subpopulation (blue), corresponding to positive values of $m$, exhibits sustained, large-amplitude activity that dynamically tracks the target.
The second subpopulation (red) instead has low mean activity and temporally sparse activation.
Nevertheless, learning strongly promotes this subpopulation because its activity is correlated over time with the readout error, as measured by the conjugate field $\hat{y}_\star(t)$.
Its activity peaks following input pulses, when the readout should be large but still lies below the target.

Similar results are observed in the sigmoidal network, where the odd symmetry of the activation function gives rise to mirror-symmetric, non-Gaussian connectivity distributions [Fig.~\ref{fig:act}(c)].
Clustering identifies two pairs of symmetric subpopulations, all exhibiting large-amplitude activity.
The two pairs nevertheless play distinct computational roles, as indicated by opposite temporal correlations between the activity and the error in the latent dynamics, measured by the conjugate field $\hat{\kappa}_\star(t)$.
While the first pair increases the latent variable, for example in response to input pulses, the second pair decreases it, for example when pulses arrive while the readout is already high and could otherwise drive it above the target.
Thus, as expected from Eq.~\eqref{eq:delta}, in both networks, subpopulations with distinct connectivity profiles exhibit distinct forms of temporal and functional specialization.

\textit{Discussion}---
Whether trained networks encode information in segregated subpopulations of specialized units or along activity dimensions that engage the entire population is debated in both machine learning \citep{jarvis2025theory,locatello2020weakly,higgins2017beta,elhage2022superposition,cammarata2026clean,tigges2026neurons} and neuroscience \citep{dubreuil2022role,yang2019task,dobs2022brainlike}.
In lrRNNs, functional specialization is associated with the subpopulation structure of non-Gaussian, multimodal connectivity distributions.
This structure has so far been imposed by construction \citep{beiran2021shaping} or inferred from trained networks \citep{dubreuil2022role,valente2022extracting}. Our theory shows how this structure emerges through learning and reveals how temporal overlaps between unit activity and the conjugate fields, which measure task errors and loss sensitivities, shape the functional properties of these subpopulations.
These properties also depend strongly on the activation function, with threshold-linear functions, which are arguably closer to biological firing-rate responses than sigmoids, yielding subpopulations with stronger temporal specialization \citep{yang2019task}.

Learning in neural networks is commonly divided into two regimes: one in which internal activations adapt to the task (rich), and one in which they do not (lazy) \citep{chizat2019lazy}.
Under the $\mu$P scaling used here, learning is in a rich regime \citep{song2018mean, fischer24}, with lazy learning recovered only as $\gamma\to0$.
We show that, in lrRNNs, rich learning can take two qualitatively different forms, depending on the adaptation strength $\gamma$.
The weights can develop correlations while their distribution remains approximately Gaussian, or instead become strongly non-Gaussian, giving rise to functional subpopulations.
The latter regime corresponds to greater computational flexibility and improved performance during complex dynamical tasks.
A benefit of lrRNNs is that both regimes can be identified directly from the learned weights, whose distribution our theory yields, whereas mean-field theories of learning in full-rank networks rely on activity kernels \citep{li2021statistical, fischer24,rubin2024unified,lauditi2025adaptive,clark2026structure,bauer2026unified}.

Our work opens several directions. One is to go beyond equilibrium weight distributions to describe the out-of-equilibrium trajectory of training \citep{zhang2026saddle}, and beyond Gaussian priors, which would give access to continual and curriculum learning \citep{nguyen2018variational,saglietti2022analytical}. Another is to treat other systems whose interactions admit a low-rank description, such as spiking networks \citep{podlaski2024approximating, schmutz2025emergent} and ecological communities \citep{thibeault2024lowrank}. A third is to predict the subpopulation structure associated with specific brain computations and to test these predictions at the level of activity, through neural recordings \citep{dubreuil2022role,hirokawa2019frontal,tissot2026sensorimotor}, or at the level of connectivity, through connectomics data \citep{microns2025functional,kuan2024synaptic}. In support of the latter test, the non-Gaussian connectivity structure in our networks remains apparent when the low-rank weights are estimated from the full connectivity matrix by singular value decomposition \citep{clark2025connectivity,thibeault2024lowrank,pospisil2024fly} (Supplemental Material).

\textit{Acknowledgments}---The authors thank Jake Laherty, Alessandro Breccia and Agostina Palmigiano for helpful discussions, and Jan Bauer for sharing the code of his study.
L.~S. thanks Bastian Epping for discussions regarding the sampling algorithm.
L.~S., D.~D., and M.~H. are supported by the Deutsche Forschungsgemeinschaft (DFG, German Research Foundation) as part of the SPP 2205-533396241 and DFG grant 561027837/HE 9032/4-1.
D.~G.~C. is supported by the Flatiron Institute, a division of the Simons Foundation.
F.~M. is supported by the Simons Foundation Collaboration on the Global Brain, Transition To Independence grant 00024187.

\textit{AI Use Disclosure}---We used Claude Opus 5.5 (Anthropic)
and GPT-6 Astra (OpenAI) to assist with writing code, generating
figures, checking analytical calculations, and proofreading the
manuscript. We guided the tools with task-specific instructions
and supplied the relevant code, equations, or draft text. We tested
the code, checked the figures against the underlying results,
independently verified the analytical calculations, and reviewed
the suggested edits. We take responsibility for the final manuscript.

\bibliography{refs}

\appendix
\section{End Matter}

\emappendix{app:discretization}{Discretization of time}We formulate the theory in continuous time, but perform numerical calculations in discrete time, with small time step $\Delta t$ (Supplemental Material). Eq.~\eqref{eq:def_dynamics} is integrated using the Euler method, and time integrals are approximated by sums.

\emappendix{app:partition}{Partition function}To arrive at the partition function in Eq.~\eqref{eq:bayes_action}, we enforce the definition of the latent variables, Eq.~\eqref{eq:def_kappa}, using the Fourier representation of Dirac distributions. This is achieved by inserting
\begin{align}\label{eq:delta_enforce}
1=\int\D\bm{\kappa}\int\D\hat{\bm{\kappa}}\,e^{-\int_{0}^{T} dt\,\hat{\bm{\kappa}}^{\top}(t)\,\Big(N\bm{\kappa}(t)-\sum_{j=1}^{N}\bm{n}_{j}\phi(x_{j}(t))\Big)}
\end{align}
into Eq.~\eqref{eq:partition_function}, where $\int\D{\bm{\kappa}}$ and $\int\D\hat{\bm{\kappa}}$ indicate, respectively, the product over rank $r$ and discretized time points $t_n$ of the integral $\int_{-\infty}^{\infty}d\kappa_{r}(t_{n})$ and $\int_{-i\infty}^{i\infty}\frac{N\dt d\hat{\kappa}_{r}(t_{n})}{2\pi i}$ in the limit $\Delta t\to0$.
In the same way, we also enforce the definition of the readout, Eq.~\eqref{eq:def_readout}. Details are given in the Supplemental Material. Because the prior factorizes across units, the integral over the weights factorizes into $N$ identical single-unit integrals, which yields the common factor $N$ in the exponent of Eq.~\eqref{eq:bayes_action} and the single-unit cumulant-generating function below.

In the action $\mathcal{S}$ of Eq.~\eqref{eq:bayes_action}, the task-naive term reads
\begin{align}
\mathcal{S}_{0}(\bm{y},\hat{\bm{y}},\bm{\kappa},\hat{\bm{\kappa}}|\bm{I})={}&\int_{0}^{T}dt\,\big[\bm{y}^{\top}(t)\hat{\bm{y}}(t)+\bm{\kappa}^{\top}(t)\hat{\bm{\kappa}}(t)\big]\notag\\
&-\mathcal{W}\big(\hat{\bm{y}},\hat{\bm{\kappa}}|\bm{\kappa},\bm{I}\big),
\label{def:single_site_action}
\end{align}
where the cumulant-generating function is defined as
\begin{align}
\mathcal{W}\big(\hat{\bm{y}},\hat{\bm{\kappa}}&|\bm{\kappa},\bm{I}\big)=\ln\int d\bm{w}\,p(\bm{w})\notag\\
&\times e^{\int_{0}^{T}dt\,(\bm{n}^{\top}\hat{\bm{\kappa}}(t)+\bm{v}^{\top}\hat{\bm{y}}(t)/\gamma)\,\phi(\bm{m}^{\top}\tilde{\bm{\kappa}}(t)+\bm{u}^{\top}\tilde{\bm{I}}(t))},
\label{def:single_site_cgf}
\end{align}
from which the posterior, Eq.~\eqref{eq:tilted_weights}, can be identified.

\emappendix{app:saddle}{Saddle-point approximation}Because the exponent in Eq.~\eqref{eq:bayes_action} is proportional to $N$, for $N\to\infty$ the integrals over the conjugate fields $\hat{\bm{\kappa}}$ and $\hat{\bm{y}}$ concentrate at the values for which the task-naive term $\mathcal{S}_{0}$ is maximized \citep{touchette2009large}.
For the same reason, the integrals over the dynamical variables $\bm{\kappa}$ and $\bm{y}$ concentrate at the values for which the full action $\mathcal{S}$ is minimized, yielding the min--max problem
\begin{align}
Z\overset{N\to\infty}{\asymp}{}&\exp\Big({-N\,\min_{\bm{y},\bm{\kappa}}\max_{\hat{\bm{y}},\hat{\bm{\kappa}}}\,\mathcal{S}(\bm{z},\bm{y},\hat{\bm{y}},\bm{\kappa},\hat{\bm{\kappa}}|\bm{I})}\Big).
\notag
\label{eq:minmax}
\end{align}
We solve this problem by taking functional derivatives of the action and setting them to zero, which yields self-consistent equations for the dynamical variables and conjugate fields.
In particular, the saddle-point equation for the latent variables $\bm{\kappa}_{\star}(t)$ reads
\begin{equation}
    \bm{\kappa}_{\star}(t)=\left\langle \bm{n}\,\phi(\bm{m}^{\top}\tilde{\bm{\kappa}}_{\star}(t)\,+\,\bm{u}^{\top}\,\tilde{\bm{I}}(t))\,\right\rangle _{p(\bm{w}|\bm{z},\bm{I})},
    \label{eq:kappa_saddle}
\end{equation}
and, likewise, the saddle-point equation for the readout $\bm{y}_{\star}(t)$ reads
\begin{equation}\label{eq:saddle_y}\bm{y}_{\star}(t)=\frac{1}{\gamma}\left\langle \bm{v}\,\phi(\bm{m}^{\top}\tilde{\bm{\kappa}}_{\star}(t)\,+\,\bm{u}^{\top}\,\tilde{\bm{I}}(t))\right\rangle _{p(\bm{w}|\bm{z},\bm{I})}.
\end{equation}
Finally, the saddle-point equation for the conjugate field $\hat{\bm{\kappa}}_{\star}(t)$ reads
\begin{align}
\frac{d \hat{\bm{\kappa}}_{\star}(t)}{d  t}={}&\hat{\bm{\kappa}}_{\star}(t)-\Big\langle\bm{m}\,\big[\bm{n}^{\top}\hat{\bm{\kappa}}_{\star}(t)+\bm{v}^{\top}\hat{\bm{y}}_{\star}(t)/\gamma\big]\notag\\
&\times\phi'\big(\bm{m}^{\top}\tilde{\bm{\kappa}}_{\star}(t)+\bm{u}^{\top}\tilde{\bm{I}}(t)\big)\Big\rangle_{p(\bm{w}|\bm{z},\bm{I})},\label{eq:saddle_kappahat}
\end{align}
which is solved backward, starting from $\hat{\bm{\kappa}}_{\star}(T)=0$. Further details are given in the Supplemental Material.

We now show that, for any value of $\gamma$, the readout $\bm{y}_{\star}(t)$ is a kernel ridge regression estimate of the target.
Conditioned on $\bm{u}$ and $\bm{m}$, the readout weights $\bm{v}$ are Gaussian, with unit covariance and mean $\Delta_2=\int_0^T dt\,\phi(x(t))\,\hat{\bm{y}}_{\star}(t)/\gamma$, where $x(t)=\bm{m}^{\top}\tilde{\bm{\kappa}}_{\star}(t)+\bm{u}^{\top}\tilde{\bm{I}}(t)$. Inserting this into Eq.~\eqref{eq:saddle_y}, and using $\hat{\bm{y}}_{\star}(t) = \gamma^2(\bm{z}(t) - \bm{y}_{\star}(t))/(\sigma^{2}\Dout T)$ (as given in the main text), we obtain
\begin{equation}
\bm{y}_{\star}(t)=\int_0^T \frac{dt'}{T}\,C_{\star}(t,t')\,\frac{\bm{z}(t')-\bm{y}_{\star}(t')}{\sigma^2\Dout},\label{eq:kernel_ridge}
\end{equation}
where $C_{\star}(t,t')=\langle\phi(x(t))\,\phi(x(t'))\rangle_{p(\bm{w}|\bm{z},\bm{I})}$ is the activity correlation function. Solving Eq.~\eqref{eq:kernel_ridge} for the readout gives $\bm{y}_{\star}=C_{\star}(C_{\star}+\sigma^2\Dout\Id)^{-1}\bm{z}$, where $C_{\star}$ acts on functions of time through $\int_0^T dt'/T$. This solution is the kernel ridge regression estimate of the target $\bm{z}(t)$, with kernel $C_{\star}(t,t')$ and regularization $\sigma^2\Dout$. Note that the parameter $\gamma$ enters only through the activation $x(t)$ defining the kernel. %

When $\sigma\rightarrow\infty$, both conjugate fields vanish, and the posterior reduces to the prior. The readout, Eq.~\eqref{eq:kernel_ridge}, also vanishes.
When $\gamma\to0$, both conjugate fields again vanish. To see this, note that since $\bm{y}_{\star}=\order{1}$ [Eq.~\eqref{eq:kernel_ridge}], its conjugate field $\hat{\bm{y}}_{\star}/\gamma$ and therefore the posterior mean of $\bm{v}$, $\Delta_2$, are both $\order{\gamma}$.
The driving term in Eq.~\eqref{eq:saddle_kappahat} is the product of $\hat{\bm{y}}_{\star}/\gamma$ and an average linear in $\bm{v}$, and is thus $\order{\gamma^2}$; the remaining terms are proportional to $\hat{\bm{\kappa}}_{\star}(t)$. With $\hat{\bm{\kappa}}_{\star}(T)=0$, we obtain that $\hat{\bm{\kappa}}_{\star}(t)=\order{\gamma^2}$.
The single-unit posterior, Eq.~\eqref{eq:tilted_weights}, thus again reduces to the prior.
Nevertheless, the readout generally remains nonzero. It is given by Eq.~\eqref{eq:kernel_ridge}, with $C_{\star}(t,t')$ computed from a task-naive network.

Small values of $\gamma$ can amplify fluctuations in the readout, Eq.~\eqref{eq:def_readout}. The readout of a finite network concentrates on its saddle-point estimate, Eq.~\eqref{eq:kernel_ridge}, only if the network is sufficiently large, $N\gamma^2\gg1$. To see this, note that for fixed input and recurrent weights the loss, Eq.~\eqref{eq:def_loss}, is quadratic in the readout weights, so that the posterior over the readout weights is exactly Gaussian. Each readout weight has a variance $\order{1}$. The readout, Eq.~\eqref{eq:def_readout}, sums $N$ such weights with the prefactor $1/(\gamma N)$, so that its fluctuations around the mean have variance $\order{1/(\gamma^2N)}$, negligible only for $N\gamma^2\gg1$.

\begin{figure}
    \centering
    \includegraphics[width=\columnwidth]{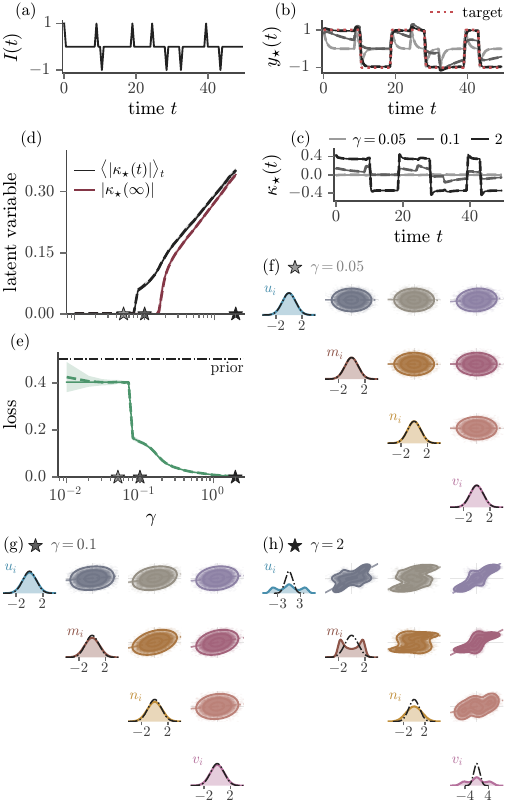}
    \caption{\small\textbf{Learning regimes in the flip-flop task.}
    (a) Task input.
    (b) Readout. Shades of gray indicate different values of the adaptation strength $\gamma$.
    (c) Internal dynamics, in terms of the latent variable $\kappa_{\star}(t)$.
    (d) Absolute value of the latent variable, averaged during the duration of the trial (black) and the fixed point of its autonomous dynamics (brown).
    (e) Task loss.
    (f)--(h) Connectivity distributions for the values of $\gamma$ indicated by stars in (d) and (e). Details as in Fig.~\ref{fig:gamma}.
    }
    \label{fig:appendix_flipflop}
\end{figure}

\begin{figure}
    \centering
    \includegraphics[width=\columnwidth]{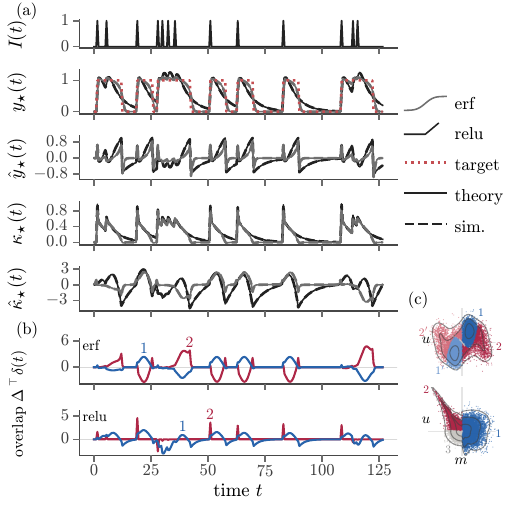}
    \caption{\small \textbf{Clustering into functional subpopulations.} (a) Observables of the boxcar task, used in Fig.~\ref{fig:act}.
    (b) Overlap $\bm{\Delta}(\bm{u},\bm{m})^{\top}\bm{\delta}(\bm{u},\bm{m},t)$, used for clustering, averaged across units of each subpopulation.
    (c) Joint distribution of $\bm{u}$ and $\bm{m}$. Details as in Fig.~\ref{fig:act}.}
    \label{fig:appendix_responsibility}
\end{figure}

\emappendix{app:tasks}{Task details}In the cycling task (Figs.~\ref{fig:model_sketch} and~\ref{fig:gamma}), the network has two input channels and one readout.
A brief pulse on either channel starts a fast, small-amplitude oscillation in the target.
A second pulse on the same channel switches the target to a slow, large-amplitude oscillation.
The inputs also include white noise that should be ignored.
The channel used for delivering input pulses and the phase of target oscillations vary across trials.

In the boxcar task (Fig.~\ref{fig:act}),
the network has one input channel and one readout.
Following each input pulse, the target is set to a high value for a fixed duration. If another pulse arrives during this interval, the interval restarts from that pulse.

\emappendix{app:flipflop}{Validation on the flip-flop task}To assess the robustness of the regimes reported in Fig.~\ref{fig:gamma}, we performed a similar analysis on a rank-one network trained on the flip-flop task (Fig.~\ref{fig:appendix_flipflop}), for which the readout target coincides with the sign of the most recent input pulse [Figs.~\ref{fig:appendix_flipflop}(a) and~\ref{fig:appendix_flipflop}(b)].
For this task too, varying the adaptation strength $\gamma$ reveals three distinct regimes.
At small $\gamma$, the distribution of the recurrent weights remains close to the prior [Fig.~\ref{fig:appendix_flipflop}(f)], the latent dynamics remain unchanged [Figs.~\ref{fig:appendix_flipflop}(c) and~\ref{fig:appendix_flipflop}(d)], and the loss decreases only marginally [Fig.~\ref{fig:appendix_flipflop}(e)].
At intermediate $\gamma$, the recurrent weights develop correlations, but their distribution remains close to Gaussian [Fig.~\ref{fig:appendix_flipflop}(g)].
These correlations reshape the latent dynamics [Figs.~\ref{fig:appendix_flipflop}(c) and~\ref{fig:appendix_flipflop}(d)], leading to a sharp drop in the loss [Fig.~\ref{fig:appendix_flipflop}(e)].
As $\gamma$ increases, the connectivity distribution eventually develops a correlation large enough to cause two symmetric fixed points to emerge continuously in the dynamics of $\kappa_{\star}(t)$ [Fig.~\ref{fig:appendix_flipflop}(d)], reminiscent of a second-order phase transition.
Their emergence further reduces the loss [Fig.~\ref{fig:appendix_flipflop}(e)]. At large $\gamma$, non-Gaussianity in the weights becomes more prominent [Fig.~\ref{fig:appendix_flipflop}(h)].

\emappendix{app:clustering}{Clustering into functional subpopulations}
We use our theory to cluster units into functional subpopulations.
Relative to the prior, the degree of non-Gaussianity of the posterior distribution of $\bm{u}$ and $\bm{m}$ is controlled by $\|\bm{\Delta}(\bm{u},\bm{m})\|^2$ [Eq.~\eqref{eq:posterior_um}], with $\bm{\Delta}(\bm{u},\bm{m})$ defined around Eq.~\eqref{eq:delta}.
Since $\|\bm{\Delta}(\bm{u},\bm{m})\|^2=\int_0^T dt\,\bm{\Delta}(\bm{u},\bm{m})^\top\bm{\delta}(\bm{u},\bm{m},t)$, at each time point, only the
component of $\bm{\delta}(\bm{u},\bm{m},t)$ that is aligned with $\bm{\Delta}(\bm{u},\bm{m})$ contributes to the tilt.
The overlap $\bm{\Delta}(\bm{u},\bm{m})^\top\bm{\delta}(\bm{u},\bm{m},t)$ thus measures how strongly the time point $t$ contributes to the task-adapted weights of a unit with input and recurrent weights $(\bm{u},\bm{m})$.
To cluster units by their overlap, we first divide each unit's overlap by its norm over time.
We then apply $k$-means clustering to the normalized overlap profiles, treating time points as features (details in the Supplemental Material).
The overlap $\bm{\Delta}(\bm{u},\bm{m})^\top\bm{\delta}(\bm{u},\bm{m},t)$ is shown, for a full trial of the boxcar task, in Fig.~\ref{fig:appendix_responsibility}(b). In the bottom rows of the insets of Fig.~\ref{fig:act}, for illustrative purposes, we plot only the contributions to this overlap originating from one of the two conjugate fields, namely ${\Delta}_2(\bm{u},\bm{m})\,{\delta}_2(\bm{u},\bm{m},t)$ [Fig.~\ref{fig:act}(b)] or ${\Delta}_1(\bm{u},\bm{m})\,{\delta}_1(\bm{u},\bm{m},t)$ [Fig.~\ref{fig:act}(c)].

\typeout{get arXiv to do 4 passes: Label(s) may have changed. Rerun}
\end{document}